\documentclass{JFM-FLM_Au}
\usepackage{xcolor}
\graphicspath{{figures/}}

\newcommand{\yp}{y^+}
\newcommand{\Ret}{Re_\tau}
\newcommand{\up}{U^+}
\newcommand{\eps}{\varepsilon}
\newcommand{\uv}{\overline{u'v'}}

\lefttitle{P. Schlatter and others}
\righttitle{Journal of Fluid Mechanics}

\title{The dip and the hump of the log-law indicator function: a universal inner structure of wall turbulence}

\author{Philipp Schlatter\aff{1}, Jie Yao\aff{2}, Daniele Massaro\aff{3}, Fazle Hussain\aff{4} \and Ramis \"Orl\"u\aff{5}}

\affiliation{\aff{1}Institute of Fluid Mechanics (LSTM), Friedrich--Alexander--Universit\"at Erlangen--N\"urnberg (FAU), 91058 Erlangen, Germany
\aff{2}Advanced Research Institute of Multidisciplinary Science, Beijing Institute of Technology, Beijing 100081, China
\aff{3}Department of Applied Mathematics and Theoretical Physics, University of Cambridge, Wilberforce Road, Cambridge CB3 0WA, UK
\aff{4}Department of Mechanical Engineering, Texas Tech University, Lubbock, TX 79409, USA
\aff{5}Department of Mechanical, Electrical and Chemical Engineering, OsloMet -- Oslo Metropolitan University, 0166 Oslo, Norway}

\corresau{Philipp Schlatter, \email{philipp.schlatter@fau.de}}
\begin{document}
\maketitle

\begin{abstract}
The log-law indicator function $\beta=\yp\,\mathrm{d}\up/\mathrm{d}\yp$ does not approach $1/\kappa$
monotonically. Above the buffer layer it falls to a minimum (the \emph{dip}, $\beta\simeq2.30$ at
$\yp\simeq70$) and rises to a maximum (the \emph{hump}, $\beta\simeq2.6$ at $\yp\simeq400$--$600$).
Using data from direct and highly resolved large-eddy simulations of pipe, channel, plane Couette and boundary-layer flow up to
$\Ret\approx10^4$, channel data at $\Ret\approx1.6\times10^4$ and experimental data up to $\Ret\approx5.5\times10^4$, we show that the dip occurs in all four flows at the same position in wall units, independent of the mean pressure gradient. The hump is separated from the outer region in channel flow, where its maximum moves inward and decreases slowly with $\Ret$, and appears as a shoulder in pipe flow, where the outer rise is steeper. An
inner eddy-viscosity function alone matches all simulations below $Y=y/\delta=0.1$ within $2\,\%$ and, determined from
three flows, predicts the fourth within about $2\,\%$. The exact identity
$\beta=(\yp\eps^+/-\uv^+)(P/\eps)$ relates the features to the turbulent kinetic energy budget. The dip
lies in an energy sink ($P/\eps\approx0.90$) fed by energy produced in the buffer layer, the hump in a region of
energy surplus ($P/\eps\approx1.08$) that is exported outward, and the eddy-viscosity modulation of the
model follows $\eps/P$. The fitted von K\'arm\'an constant therefore depends on how this structure is treated. Ignoring the hump gives $0.386$, ignoring the dip $0.442$, and accounting for both $\kappa=0.41\pm0.015$, which explains much of the scatter
of reported values.
\end{abstract}


\section{Introduction}

The indicator function $\beta(\yp)\equiv\yp\,\mathrm{d}\up/\mathrm{d}\yp$ is a very sensitive
test of the logarithmic law $\up=\kappa^{-1}\ln\yp+B$, for which $\beta=1/\kappa$. Its value in the
range where a log law is usually fitted depends on flow type, data set and fitting window, and so does the von K\'arm\'an constant
$\kappa$: $0.384$ from the channel at $\Ret=5200$ \citep{LeeMoser2015}, $0.39$--$0.42$ from pipe
experiments \citep{McKeon2004,Bailey2014}, $0.392$ after correcting for the pressure gradient
\citep{Luchini2017,Luchini2018} and $0.42$--$0.43$ from matched asymptotic expansions
\citep{Monkewitz2021,MonkewitzNagib2023}. The non-monotonic approach of $\beta$ to its overlap value
has been noticed before. \citet{Osterlund2000} placed the start of the log layer at $\yp\approx200$ because $\beta$ is not constant below it, \citet{Luchini2018} described an overshoot near $\yp\approx40$ (the dip region) fixed in wall units. 
\citet{Monkewitz2021} proposed a ``late start'' of the log law, \citet{MonkewitzNagib2023} identified a `hump' of $\beta$ below $\yp\approx10^3$ in channel and pipe DNS and in the Superpipe data, which belongs to the inner expansion and on which the $\kappa\approx0.384$ of \citet{LeeMoser2015} is based, and \citet{Monkewitz2026} fitted the inner
oscillations by exponentials while noting that their physical origin is unknown.
\citet{LeeMoser2015} and \citet{Apostolidis2022} reported a minimum of $P/\eps$ at $\yp\approx60$, independent of $\Ret$, and a maximum further out, whose role \citet{Apostolidis2022} left open. Neither related these extrema to the mean profile.

These observations matter beyond the value of $\kappa$. The classical overlap layer rests on an eddy viscosity $\nu_t=\kappa u_\tau y$ and on local equilibrium of the turbulent kinetic energy (TKE), $P=\eps$ \citep{Townsend1976}. Both assumptions also underlie equilibrium wall functions and wall models for large-eddy simulation, which are typically matched at $\yp=O(10^2$--$10^3)$, precisely where $\beta$ is not constant. Systematic and universal departures of $\beta$ from $1/\kappa$ must have a physical cause, visible in the budgets of the Reynolds stresses.

The non-monotonic approach of $\beta$ and the extrema of $P/\eps$ have thus each been observed, but separately. Here we link them through an exact identity, describe both features by a single inner eddy-viscosity function, test it across flows with and without mean pressure gradient, relate it to the local production--dissipation imbalance and the resulting TKE flux, and quantify the consequence for $\kappa$.

\section{Data}
We use simulation data of pipe flow (\citealt{Yao2023}, $\Ret=1000$--$5200$; \citealt{Yang2026}, $\Ret=10\,080$), channel flow (\citealt{LeeMoser2015}, $\Ret=1000$--$5200$; \citealt{KanedaYamamoto2021,YamamotoTsuji2018}, $\Ret=3996$, $7987$; \citealt{YamamotoTsuji2026}, $\Ret=15\,995$), Couette flow (\citealt{LeeMoser2018}, $\Ret=500$; \citealt{PirozzoliBO2014}, $\Ret=989$) and zero-pressure-gradient boundary layers (LES of \citealt{EitelAmor2014}, $\Ret=960$--$2480$, and an in-house DNS at $\Ret\approx2129$), summarised in table~\ref{tab:data}. In the inner region, $\yp\lesssim200$, their indicator functions agree within $0.04$. The largest offset, a dip $0.04$ higher in the Yamanashi channel data (CH-YT), is mostly a resolution effect: in that database at $\Ret=1000$ the dip rises from $2.30$ to $2.33$ when the streamwise grid spacing increases from $\Delta x^+=8$ to $18.5$, and the production runs use $\Delta x^+\approx18$. The pipe data of \citet{Pirozzoli2021} show a dip $0.12$ higher, well beyond this effect, and are not used.

TKE budgets are taken from Lee \& Moser (channel, Couette) and the Yamanashi database (CH-YT), which close to $0.1\,\%$ and $0.5\,\%$ of $\eps$. The pipe budgets of Yao et al.\ close only to $4$--$5\,\%$ at $\yp\approx300$--$450$; their production matches the channel at $\Ret=5200$ to $0.4\,\%$ for $\yp\lesssim200$ while the dissipation is $2$--$2.4\,\%$ lower, so the residual is attributed mainly to the dissipation and shown as an uncertainty band.

The use of each data set was fixed in advance (table~\ref{tab:data}). (i) The model constants are fitted only to simulations with $\Ret\ge900$, so that the dip and the onset of the hump ($\yp\lesssim200$) lie at $Y<0.25$ in every flow. (ii) Budget quantities are quoted only from budgets closing to better than $1\,\%$ of $\eps$. (iii) Experiments and the channel DNS at $\Ret=15\,995$ are used only for validation (\S\,\ref{sec:kappa}).

\begin{table}
\centering\footnotesize\setlength{\tabcolsep}{3pt}
\begin{tabular}{lllll}
\toprule
Name & Flow & Source & $\Ret$ & Use\\
\midrule
CH-LM & channel & \citet{LeeMoser2015} & $1000$, $2000$, $5200$ & fit, budgets\\
CH-YT & channel & \citet{KanedaYamamoto2021} & $3996$, $7987$ & fit ($7987$), budgets\\
 &  &  \citet{YamamotoTsuji2018} &  & \\
CH-YT & channel & \citet{YamamotoTsuji2026} & $15\,995$ & validation\\
PI-YA & pipe & \citet{Yao2023} & $1000$, $2000$, $5200$ & fit, budgets$^a$\\
PI-YG & pipe & \citet{Yang2026} & $10\,080$ & fit\\
CO-PB & Couette & \citet{PirozzoliBO2014} & $989$ & fit\\
CO-LM & Couette & \citet{LeeMoser2018} & $500$ & budgets\\
BL-EA & ZPG BL, LES & \citet{EitelAmor2014} & $960$--$2480$ & fit\\
BL-NW & ZPG BL, DNS & present & $2129$ & fit\\
PI-SP & pipe, exp. & \citet{McKeon2004} & $5100$--$55\,000$ & validation\\
BL-MB & ZPG BL, exp. & \citet{Samie2018} & $6100$, $10\,100$ & validation\\
\bottomrule
\end{tabular}
\caption{Data sets, names used in the text, and their use. ZPG BL: zero-pressure-gradient boundary layer. $^a$Budget residual $4$--$5\,\%$ of $\eps$, shown as uncertainty band. CO-LM is used for budgets only because of its low $\Ret$.}
\label{tab:data}
\end{table}

\section{A universal inner function}

The composite
\begin{equation}
\beta=\beta_{\rm in}(\yp)+F\,[\beta_{\rm out}(Y)-\kappa^{-1}],\qquad
\beta_{\rm in}=\frac{\yp}{1+\nu_{\rm in}^+},\qquad
F=1-\mathrm{e}^{-(\yp/y_F)^2},\label{eq:comp}
\end{equation}
with $Y=y/\delta$ and $y_F=y_{F,1000}(\Ret/1000)^q$, separates a Reynolds-number-independent inner
part from flow-specific outer corrections. The fit gives $q\approx1$, i.e.\ the outer correction enters at a fixed $Y\approx0.19$. The inner eddy viscosity is
\begin{equation}
\nu_{\rm in}^+=\kappa\yp D(\yp)\,\bigl[1+b_1\Lambda_1-b_2\Lambda_2\bigr],\quad
D=\bigl[1-\mathrm{e}^{-(\yp/A)^p}\bigr]^{2/p},\quad
\Lambda_i=\exp\!\Bigl[-\frac{\ln^2(\yp/y_i)}{2\sigma_i^2}\Bigr],\label{eq:nu}
\end{equation}
a generalised van Driest damping modulated by a log-normal \emph{excess} of eddy viscosity ($b_1$,
producing the dip) and a \emph{deficit} ($b_2$, producing the hump). The outer parts are
$\beta_{\rm out}=Y(1-Y)/g$ with $g=(1-\xi^2)(a_0+a_1\xi^2+a_2\xi^4)$, $\xi=1-Y$, $a_1=\kappa/2-a_0-a_2$
for pipe and channel, and $\beta_{\rm out}=(\kappa^{-1}+c_1Y+c_2Y^2)\mathrm{e}^{-(Y/Y_d)^m}$ for
boundary layer and Couette, each with its own constants. All constants are fitted jointly to $\up$
and $\beta$ of the simulations in table~\ref{tab:data}. The inner constants are in
table~\ref{tab:k}. The inner function has its buffer maximum $\beta=5.60$ at $\yp=9.6$, the dip
$2.30$ at $72$, the hump $2.60$ near $500$ and $B\approx5.3$.

Each element of (\ref{eq:nu}) has a direct interpretation. The damping $D$ describes the viscous
sublayer and buffer layer, where the wall-normal velocity fluctuations are blocked by the wall and
turbulent mixing grows from zero. With $p\approx0.82$ and $A\approx15$ it reproduces the buffer maximum of $\beta$ at $\yp\approx10$, just below the maximum of TKE production at $\yp\approx11$ \citep{Laadhari2002}.
The first bump
($y_1\approx47$, width $\sigma_1\approx0.5$, i.e.\ a factor $\mathrm{e}^{0.5}\approx1.6$ in $\yp$)
increases the eddy viscosity by up to $16\,\%$ relative to the damped value $\kappa\yp D$ (at most $4\,\%$ above $\kappa\yp$) just above the buffer layer, the second
($y_2\approx480$, $\sigma_2\approx0.76$, a factor $2.1$) reduces it by up to $6\,\%$ over almost one
decade. Both are inner-scaled features of the mixing, centred at fixed $\yp$, rather than oscillations decaying in outer units \citep{Monkewitz2026}. The log-normal form, a bump localised in $\ln\yp$, is an empirical choice, but \S\,\ref{sec:R} shows that the modulation factor $1+b_1\Lambda_1-b_2\Lambda_2$ follows the measured ratio $\eps/P$.

\begin{figure}
\centering
\includegraphics[width=\textwidth]{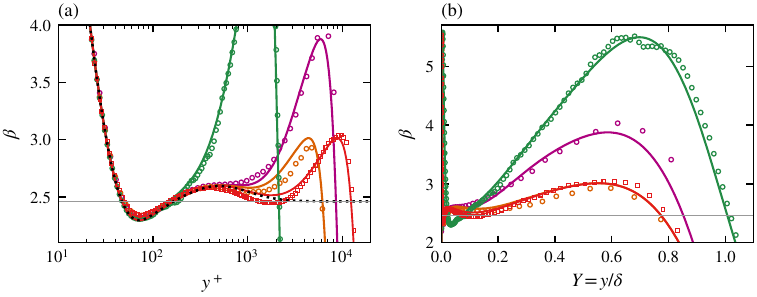}
\caption{Indicator function in (a) inner and (b) outer scaling for pipe flow (PI-YG, $\Ret=10\,080$, purple),
channel flow (CH-YT, $\Ret=7987$, orange) and the boundary layer (BL-NW, $\Ret\approx2129$, green), and the channel at $\Ret=15\,995$ (CH-YT, red, \citealt{YamamotoTsuji2026}, not used in the fit).
Symbols show the data and lines of the same colour the joint model. The black dotted line is the shared inner part
$\beta_{\rm in}$, and the grey horizontal line marks $1/\kappa$.}
\label{fig:flows}
\end{figure}

Figure~\ref{fig:flows} shows pipe, channel and boundary layer at the highest available $\Ret$. One
inner function serves all three. In Couette flow the dip is identical ($2.31$ at $\yp\approx70$). The hump follows the outer cut-off
($Y\approx0.2$--$0.3$) at low $\Ret$ but for $\Ret\gtrsim5000$ separates from it in channel flow, its maximum moving inward ($\yp\approx600$, $440$, $395$ at $\Ret=5200$, $7987$, $15\,995$) as the rising outer part recedes; in pipe flow, where that rise is steeper, only a shoulder remains. When
the inner function is fitted on three flows and only the outer constants of the fourth are fitted,
the r.m.s.\ error of $\beta$ in $30<\yp<0.15\Ret$ rises from $0.009$--$0.035$ to $0.010$--$0.055$,
i.e.\ the inner function determined without a given flow reproduces that flow within about $2\,\%$ of $\beta$. Most of the agreement is due to the inner function alone: for $30<\yp<0.1\Ret$, where $F<0.25$, $\beta_{\rm in}$ without any outer correction reproduces all fitted profiles within $0.008$--$0.052$ r.m.s.\ (median $0.025$, i.e.\ $1\,\%$ of $\beta$).

The evidence is not equally strong for the two features. The dip is the same in all four flows within $0.04$, including Couette flow, where the pressure gradient is zero. The hump is clearly separated from the outer region only in channel flow at $\Ret\gtrsim5000$; in pipe flow, where the outer rise is about twice as steep, it appears as a shoulder at the simulated $\Ret$. In Couette flow ($\Ret=989$) and the boundary layer ($\Ret\lesssim2500$) the Reynolds numbers are clearly too low to separate it, so its independence of the pressure gradient could not be tested yet.

\section{Link to the energy budget}

\subsection{Local imbalance: $P/\eps$}\label{sec:R}
With $P=-\uv\,\mathrm{d}U/\mathrm{d}y$, the identity
\begin{equation}
\beta=\underbrace{\frac{\yp\eps^+}{-\uv^+}}_{\mathcal A}\;\underbrace{\frac{P}{\eps}}_{\mathcal R}
\label{eq:AR}
\end{equation}
is exact. Since $\kappa\mathcal A=\sqrt{-\uv^+}/(\ell_\eps/\kappa y)$ with $\ell_\eps=(-\uv)^{3/2}/\eps$
tends to unity in an equilibrium layer, $\beta=1/\kappa$ requires local balance $P=\eps$, and
departures of $\beta$ from $1/\kappa$ reflect departures of $\mathcal R$ from unity. The identity does not fix the direction of cause: across the dip $\kappa\mathcal A$ varies by about $6\,\%$ and $\mathcal R$ by about $10\,\%$, and the mean momentum balance could equally be read as driving the energy imbalance. We therefore regard the budgets as an energetic description of the dip and the hump, not as a proof of their cause. Equivalently,
\begin{equation}
\nu_t^+=\ell_\eps^+\,(-\uv^+)^{1/2}\,\frac{\eps}{P},\label{eq:nut}
\end{equation}
i.e.\ the eddy viscosity is a length-scale term, which approaches $\kappa\yp$ in the log layer, multiplied by $\eps/P$. Where turbulence dissipates more than it produces locally, energy is imported and the mixing is stronger than the local shear alone would sustain. The mean gradient is then reduced and $\beta$ dips. Where production exceeds dissipation, energy is exported, the mixing is weaker, the gradient is steeper, and $\beta$ is raised.

\begin{figure}
\centering
\includegraphics[width=\textwidth]{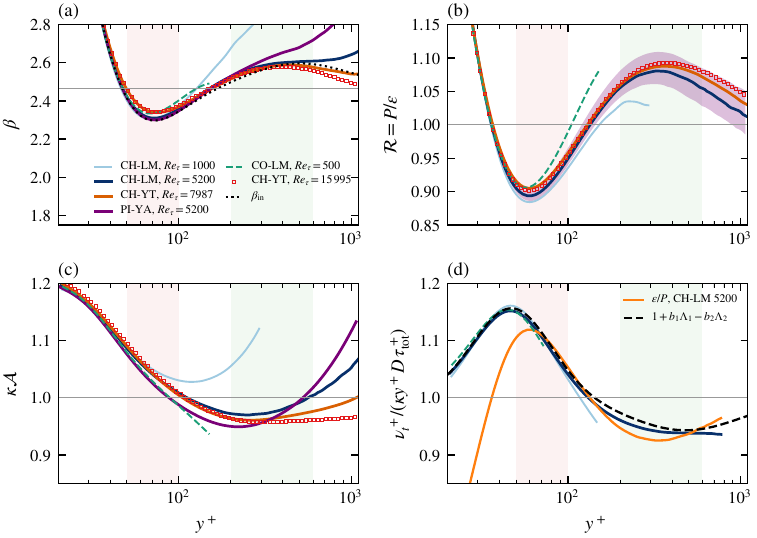}
\caption{(a) $\beta$, (b) $P/\eps$ and (c) $\kappa\mathcal A=\kappa\yp\eps^+/(-\uv^+)$, the two factors of (\ref{eq:AR}), for CH-LM, CH-YT, PI-YA and CO-LM (table~\ref{tab:data}), and CH-YT at $\Ret=15\,995$ (red symbols). In (b), the PI-YA band spans attributing the closure residual to transport (upper bound) or to dissipation (lower bound). (d) Eddy-viscosity modulation $\nu_t^+/(\kappa\yp D\tau^+_{\rm tot})$ from DNS (colours as in a), model factor $1+b_1\Lambda_1-b_2\Lambda_2$ and $\eps/P$. The shaded bands mark the dip ($50<\yp<100$) and the hump ($200<\yp<600$).}
\label{fig:budget}
\end{figure}

Figure~\ref{fig:budget} quantifies this. The dip lies close to a minimum $P/\eps=0.88$--$0.91$ at $\yp\approx60$, found in all flows and codes, including Couette flow ($0.906$). Its value rises slowly with $\Ret$ ($0.884$ to $0.905$ from $\Ret=1000$ to $7987$), while its position stays fixed. The hump lies close to a maximum $P/\eps=1.08$ at $\yp\approx320$ (CH-LM, $\Ret=5200$). The maximum grows from $1.03$ to $1.08$ between $\Ret=1000$ and $5200$ as the outer region recedes, reaches $1.09$ at $\Ret=7987$ (CH-YT), and is $1.09$ at $\yp\approx370$ also at $\Ret=15\,995$; its growth is thus slowing. For PI-YA at $\Ret=5200$ the maximum lies between $1.06$ and $1.11$, depending on whether the closure residual is attributed to dissipation or to transport, a range that contains the channel values. The other factor, $\kappa\mathcal A$ (figure~\ref{fig:budget}c), decreases monotonically from $1.16$ at $\yp\approx30$ to $0.95$--$0.97$ near $\yp\approx250$ in all flows; it partly offsets $P/\eps$ at the dip and the hump and shifts the extrema of $\beta$ outward, so the dip and the hump are carried by $P/\eps$.

Equation (\ref{eq:nut}) also tests the model directly. The eddy-viscosity modulation diagnosed from
the DNS, $\nu_t^+/(\kappa\yp D\,\tau^+_{\rm tot})$, matches the factor $1+b_1\Lambda_1-b_2\Lambda_2$ of
(\ref{eq:nu}) to $0.008$ r.m.s.\ (channel, $\Ret=5200$) and $0.010$ (Couette), and follows $\eps/P$ for
$\yp\gtrsim70$ with correlation $0.95$ (figure~\ref{fig:budget}d). The log-normal bumps of the inner
function are therefore associated with the measured production--dissipation imbalance.

\subsection{Redistribution: $P-\eps$}
\begin{figure}
\centering
\includegraphics[width=\textwidth]{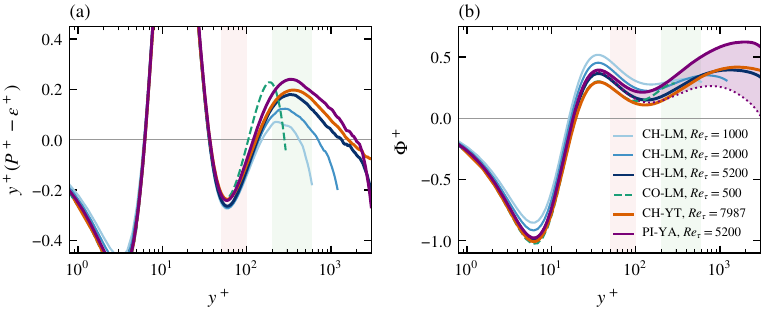}
\caption{(a) Premultiplied imbalance $\yp(P^+-\eps^+)$, whose area on the logarithmic axis is energy, and
(b) outward TKE flux $\Phi^+$ from (\ref{eq:flux}). For PI-YA, the solid line is $\int(P-\eps)$, the
dotted line is $-\int T$, and the shading between them is the closure error.}
\label{fig:flux}
\end{figure}

In pipe, channel and Couette flow, $P-\eps=-T$, where $T$ is the sum of turbulent, pressure and viscous transport. The imbalance therefore measures where energy is deposited or exported. Its integral is the wall-normal TKE flux
\begin{equation}
\Phi^+(y)=\int_0^{y}(P^+-\eps^+)\,\mathrm{d}\yp ,\label{eq:flux}
\end{equation}
which is positive when directed away from the wall; the radial divergence in pipe flow changes $\Phi^+$ by less than $0.02$ for $\yp<300$. Figure~\ref{fig:flux} shows the premultiplied imbalance
$\yp(P^+-\eps^+)$, whose area on a logarithmic axis is energy, together with $\Phi^+$. The picture is
one of three layers above the viscous sublayer. The buffer layer is a strong source and exports a
flux $\Phi^+=0.36$ (maximum at $\yp\approx37$, $\Ret=5200$). The dip region is a sink, with a
premultiplied minimum of $-0.24$ to $-0.27$ at $\yp\approx60$ in all flows. It absorbs
$0.22\,u_\tau^3$ of the buffer-layer flux, down to $\Phi^+=0.15$ at $\yp\approx136$, where $P=\eps$. The
hump region is a second source and releases $0.24\,u_\tau^3$ by $\yp\approx10^3$, which is absorbed in
the outer region. The first turning point of the flux, $\yp\approx37$, is fixed in wall units; the second converges from $\yp\approx150$ ($\Ret=1000$) to $\approx130$ ($\Ret=7987$), close to where the Reynolds-stress budgets begin to scale in outer units \citep{HoyasJimenez2008} and the overlap layer is often taken to start \citep{Monkewitz2021}. The net flux above the
buffer layer points away from the wall, so the dip region is fed from below and not by the hump
region. With increasing $\Ret$ the energy absorbed in the dip region decreases slowly, at fixed position, while the energy released by $\yp=10^3$ still grows as the outer sink recedes. As a speculative remark, \citet{Massaro2026} found from transfer entropy in a turbulent boundary layer that the dominant direction of causality reverses close to where $\Phi^+$ changes sign ($\yp\approx16$--$20$ here).

The supplementary material adds two results related to the shear stress, and the relevant velocity components. In the $\uv$ budget, the ratio of shear-stress production to destruction is $1.10$--$1.12$ in the dip region and $1.04$--$1.05$ in the hump region, converged for $\Ret\gtrsim2000$: unlike energy, which is imported into the dip region, shear stress is produced there in excess and exported. In the component-wise TKE budgets, the deficit of the dip region is supplied almost entirely by streamwise energy from the buffer layer, i.e.\ by the near-wall streaks, and the hump surplus is also exported mainly through $\overline{u'^2}$. These ``inactive'' motions \citep{Townsend1976} carry energy but little shear stress, so the TKE surplus may still adjust with $\Ret$ while the shear-stress budget, and with it $\beta$, has converged.

\subsection{Physical picture and implications}
Taken together, energy produced in the buffer layer by the near-wall cycle is transported outward and, between $\yp\approx37$ and $140$, dissipated in excess of local production. The turbulence there is more intense than the local shear can sustain, the eddy viscosity exceeds $\kappa y$ by up to $\approx4\,\%$, and $\beta$ falls below $1/\kappa$ (the dip). Beyond $\yp\approx140$ production exceeds dissipation, the surplus is exported, the mixing falls short of $\kappa y$ by $\approx6\,\%$, and $\beta$ rises above $1/\kappa$ (the hump). Equilibrium, $P=\eps$ with vanishing transport, which the classical
log law presupposes, is approached only beyond the hump: at $\Ret=15\,995$, $P/\eps$ stays within $2\,\%$ of unity for $\yp\approx1500$--$2500$, where $\beta\approx2.45$--$2.47$ \citep{YamamotoTsuji2026}. None of these steps involves the
mean pressure gradient. Why the hump is centred at $\yp\approx400$ is not explained by the budgets. We suggest that this is where the wall-attached eddies become clearly separated in scale from the near-wall cycle (streak spacing $\approx100$ viscous units), which spectrally resolved budgets \citep[e.g.][]{Cimarelli2013,LeeMoser2019} could test.

Two practical consequences follow. First, wall models that assume $\nu_t=\kappa u_\tau y$ and $P=\eps$ above $\yp\approx30$ misrepresent the eddy viscosity by up to $+4\,\%$ and $-6\,\%$ in exactly the range where wall-modelled large-eddy simulations are usually matched; equation (\ref{eq:nu}) provides a drop-in replacement. Second, any procedure that infers $u_\tau$ or $\kappa$ from
a fit of the log law in $50\lesssim\yp\lesssim10^3$ (Clauser chart, composite fits) inherits a bias
that depends on where the fit window sits relative to the dip and the hump, as first noted for the dip by \citet{Osterlund2000}.

\section{Experimental evidence and the value of $\kappa$}\label{sec:kappa}

\begin{figure}
\centering
\includegraphics[width=\textwidth]{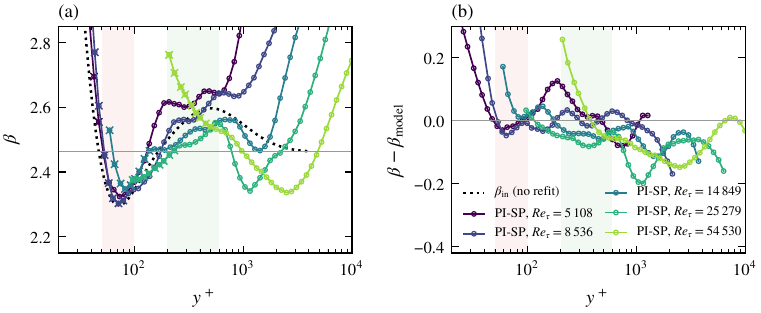}
\caption{Superpipe (PI-SP) \citep{McKeon2004}: (a) $\beta$ (crosses: $y<2d_{\rm Pitot}$) and $\beta_{\rm in}$
without refit. (b) Difference from the composite model, sampled and differentiated identically.}
\label{fig:sp}
\end{figure}

The indicator function of the Superpipe profiles is computed by a locally weighted quadratic fit in $\ln y$, and
the model, sampled at the same points, is processed identically (figure~\ref{fig:sp}). The dip
appears at $\yp\approx70$ with $\beta=2.31$--$2.33$ for $\Ret=5100$--$8500$ (within $\pm0.05$ of the
model, although these points rely on the wall-proximity correction of the Pitot probe), and the hump at
$\yp\approx300$--$500$ with $\beta=2.53$--$2.65$ at all $\Ret$ from $5100$ to $55\,000$, ten times
beyond the DNS. The boundary-layer profiles of
\citet{Samie2018} reproduce the dip ($2.31$--$2.32$) but are too noisy in $\beta$ to resolve the hump. Further from the wall, the composite model exceeds the Superpipe data by up to $0.1$ at $\Ret\approx1$--$1.5\times10^4$ and $Y=0.07$--$0.25$, a limit of the switch and the outer part. At $\Ret\gtrsim2\times10^4$, where the same range lies at $Y<0.12$, the data lie
about $0.1$ below $\beta_{\rm in}$ itself. This corresponds to a local $\kappa\approx0.42$--$0.43$, close to the $0.421$ of \citet{McKeon2004}, and would require a $u_\tau$ error of $\approx4\,\%$ to be explained by calibration; whether it is a Reynolds-number effect or a property of the experiment cannot be decided here.

The channel DNS of \citet{YamamotoTsuji2026} at $\Ret=15\,995$, twice the highest $\Ret$ of the fit, provides an independent test (figure~\ref{fig:flows}). Its dip lies at $\yp\approx75$, and its hump reaches $\beta=2.58$ at $\yp\approx395$, slightly lower and further in than at $\Ret=7987$ ($2.59$ at $440$). For the first time the return from the hump is resolved: $\beta$ falls to $2.45$--$2.47$, i.e.\ $\kappa\approx0.41$, for $\yp\approx1500$--$2500$ (where $P/\eps$ is also within $2\,\%$ of unity) before the outer rise begins. \citet{YamamotoTsuji2026} regard the hump region (their log-I, $\kappa\approx0.39$) as the inertial layer and log-II ($\yp>1100$) as influenced by the outer flow; the budgets support the opposite reading, since $P/\eps=1.09$ on the hump but is within $2\,\%$ of unity in log-II. Without refit, the model reproduces the dip within the offset of \S\,2 but places the hump further out ($\yp\approx505$) and is up to $0.07$ too high at $\yp\approx1000$--$2500$, which may explain part of the Superpipe offset.

Estimates of the lower bound of the log region range from $\yp=30$ to $600$ and beyond \citep{Marusic2013}. Because this range covers the dip and the hump, the fitted $\kappa$ depends on the bound (table~\ref{tab:k}). Without the
hump term the same data give $\kappa=0.386$, essentially the $0.384$ of \citet{LeeMoser2015}, whose
fit window $350<\yp<830$ lies on the hump, as noted by \citet{MonkewitzNagib2023}, as does the window of \citet{Osterlund2000} ($\kappa=0.38$, $200<\yp<0.15\delta^+$). The window $3\Ret^{1/2}<\yp<0.15\Ret$ of \citet{Marusic2013} ($\kappa=0.39$) starts at or beyond the hump at their $\Ret\ge1.8\times10^4$. Without the dip term the data give $0.442$. Fits that ignore the inner structure can thus return anything between about $0.38$ and $0.44$.
The joint fit gives $\kappa=0.406$; 28 bootstrap refits to resamples of the 15 fitted profiles give a median of $0.406$ with $68\,\%$ between $0.397$ and $0.416$. Adding the Superpipe profiles with one $u_\tau$ factor per profile gives $0.411$; with their nominal $u_\tau$ the pipe outer model forces $\kappa=0.445$. The amplitude of the hump also depends on how the outer correction is matched. In (\ref{eq:comp}) the switch $F$, placed at a fixed $Y\approx0.19$, suppresses the outer correction below $Y\approx0.1$, so that the overlap contains no term linear in $Y$. If the linear part of $\beta_{\rm out}$ is instead retained as the common part of the inner and outer expansions  \citep{Luchini2017,MonkewitzNagib2023}, the dip is unchanged and $\kappa=0.411$, close to the channel value $0.417$ of \citet{MonkewitzNagib2023}, but the hump of $\beta_{\rm in}$ is reduced to $2.53$ at $\yp\approx380$. Its existence and position in wall units are not affected. Whether the linear part acts down to the hump \citep{Luchini2017} or emerges only at $\yp=O(10^3)$, concealed nearer the wall by the inner expansion \citep{Monkewitz2021,MonkewitzNagib2023}, remains open. We conclude from our work $\kappa=0.41\pm0.015$.
\begin{table}
\centering\small
\begin{tabular}{ccccccccc}
\toprule
$\kappa$ & $A$ & $p$ & $b_1$ & $y_1$ & $\sigma_1$ & $b_2$ & $y_2$ & $\sigma_2$\\
\midrule
0.406 & 15.12 & 0.822 & 0.157 & 47.1 & 0.52 & 0.057 & 479 & 0.76\\
\bottomrule
\end{tabular}\\[2mm]
\begin{tabular}{lc@{\qquad}lc}
\toprule
Variant & $\kappa$ & Variant & $\kappa$\\
\midrule
Joint fit & 0.406 & Hump width $\sigma_2=0.6$ / $1.3$ & 0.400 / 0.422\\
With PI-SP$^*$ / without CO-PB & 0.411 / 0.406 & No dip ($b_1=0$) & 0.442\\
Window $\yp>50$ / $Y<0.2$ & 0.406 / 0.401 & No hump ($b_2=0$) & 0.386\\
Weight on $\beta$: 1 / 10 & 0.408 / 0.416 & Bootstrap$^\dagger$ (median, 16--84\,\%) & 0.406 (0.397--0.416)\\
\bottomrule
\end{tabular}
\caption{Top: inner constants of (\ref{eq:nu}), with switch parameters $y_{F,1000}=192$, $q=1.01$. Bottom:
sensitivity of $\kappa$. $^*$With one $u_\tau$ factor per Superpipe profile. $^\dagger$28 refits to resamples of the 15 fitted profiles.}
\label{tab:k}
\end{table}

\section{Conclusions}

The indicator function of pipe, channel, Couette and boundary-layer flow shares a dip at $\yp\simeq70$, fixed in wall units and
independent of the pressure gradient. A hump at $\yp\simeq400$--$600$ is clearly separated in channel flow and the Superpipe up to $\Ret=5.5\times10^4$; in Couette flow and the boundary layer it merges with the outer region at the available $\Ret$. Both features are described by one inner eddy-viscosity function
and are associated with the TKE redistribution: energy produced in the buffer layer is absorbed in the
dip region ($P/\eps\approx0.90$), and the hump region is a second source ($P/\eps\approx1.08$).
Because the log law starts only after the hump, the fitted $\kappa$ is not a property of the data alone but depends on how this structure is treated. With both features included the simulations give $\kappa=0.41\pm0.015$, whereas ignoring the hump or the dip gives $0.39$ or $0.44$. Open questions remain: the maximum of $\beta$ still moves inward with $\Ret$ while that of $P/\eps$ has saturated, and at $\Ret\gtrsim2\times10^4$ the Superpipe data lie about $0.1$ below $\beta_{\rm in}$. Clean TKE budgets at $\Ret\gtrsim10^4$ are needed to establish the convergence of the hump, and boundary-layer data at higher $\Ret$ with low noise in $\beta$ to confirm it in that flow.

\begin{bmhead}[Supplementary material.]
Supplementary material is available at https://doi.org/10.1017/jfm.2026.XXX. It contains the table of TKE budget extrema, the analysis of the mean momentum balance and the shear-stress budget, and the component-wise TKE budgets.
\end{bmhead}

\begin{bmhead}[Acknowledgements.]
We thank the groups of R.~Moser, Y.~Yamamoto, Y.~Tsuji and Y.~Kaneda, S.~Pirozzoli, A.~Smits, B.~McKeon and I.~Marusic for making their data available.
The generative AI tool Claude (Anthropic; model Claude Opus~5.5, accessed through the Claude desktop application in November 2026) was used to help write and run the data-processing, fitting and plotting scripts, to check the literature, and to draft parts of the text. All results, scripts and text were checked and revised by the authors, who take full responsibility for the content.
\end{bmhead}

\begin{bmhead}[Funding.]
The authors gratefully acknowledge the support and funding provided by the Bavarian Competence Network for
Scientific High Performance Computing (KONWIHR) under project Z.5-M7635.1/28/5.
\end{bmhead}

\begin{bmhead}[Declaration of interests.]
The authors report no conflict of interest.
\end{bmhead}

\begin{bmhead}[Data availability statement.]
The data shown in the figures will be deposited on Zenodo; the DOI will be provided at publication.
\end{bmhead}

\begin{bmhead}[Author ORCIDs.]
P. Schlatter, https://orcid.org/0000-0001-9627-5903;
J. Yao, https://orcid.org/0000-0001-6069-6570;
D. Massaro, https://orcid.org/0000-0002-6712-8944;
F. Hussain, https://orcid.org/0000-0002-2209-9270;
R. \"Orl\"u, https://orcid.org/0000-0002-1663-3553
\end{bmhead}

\bibliographystyle{jfm}
\bibliography{refs}
\end{document}